\documentclass[journal]{IEEEtran}

\usepackage{pifont}
\newcommand{\cmark}{\ding{51}} 
\newcommand{\xmark}{\ding{55}} 
\usepackage{cite}
\usepackage{amsmath,amssymb,amsfonts}
\usepackage{xurl}
\usepackage[colorlinks=false, hidelinks]{hyperref}
\usepackage{algorithmic}
\usepackage{graphicx}
\usepackage{textcomp}
\usepackage{xcolor}
\usepackage{booktabs}
\usepackage{comment}
\usepackage{multirow}
\usepackage[utf8]{inputenc}
\usepackage[ruled,vlined]{algorithm2e} 
\usepackage{url}
\usepackage{amsmath}
\usepackage{amssymb}
\usepackage{amsfonts}
\usepackage{bm}
\usepackage{stfloats}
\usepackage{hyperref}
\usepackage[capitalize,noabbrev]{cleveref}
\usepackage{microtype}
\usepackage{booktabs}
\usepackage{multirow}
\usepackage{threeparttable}
\usepackage{xurl}
\ifCLASSINFOpdf
\else
   \usepackage[dvips]{graphicx}
\fi

\usepackage{graphicx}
\usepackage{makecell}

\begin{document}

\title{Do We Need Autoregression for Token-Based Speech Enhancement?}

\author{
Jingyi Li,
Luca Della Libera,
Cem Subakan,
and Mirco Ravanelli
\thanks{Jingyi Li is with The Hong Kong Polytechnic
University, Hong Kong SAR, China (e-mail: kimberlylee200106@gmail.com).}
\thanks{Luca Della Libera and Mirco Ravanelli are with
Concordia University and Mila -- Quebec AI Institute,
Montreal, QC, Canada.}
\thanks{Cem Subakan is with Laval University,
and Mila -- Quebec AI Institute,
Montreal, QC, Canada.}
}

\markboth{IEEE Signal Processing Letters}
{Li \MakeLowercase{\textit{et al.}}:
Do We Need Autoregression for Token-Based Speech Enhancement?}

\maketitle

\begin{abstract}
Autoregressive (AR) token generation has been increasingly adopted in neural audio codec-based speech enhancement, yet its necessity to achieve high-quality speech enhancement remains unclear. In this paper, we investigate a fundamental question: Is autoregressive prediction necessary for high-quality token-based speech enhancement? To answer it, we explore a simple alternative: direct non-autoregressive (NAR) prediction of clean speech tokens from noisy speech representations. Specifically, we leverage pretrained WavLM features to predict clean discrete acoustic tokens in parallel, then convert them into enhanced waveforms using a pretrained neural codec decoder. To evaluate different prediction architectures, we investigate shallow and deep single-state Transformer predictors, as well as a dual-state predictor. Experiments on the DNS Challenge 2020 benchmark show that all three architectures achieve DNSMOS scores comparable to strong AR baselines such as Llase and UniSE, while requiring substantially fewer predictor parameters, lower MACs, and fewer computational operations. These results provide empirical evidence that autoregressive generation is not a prerequisite for competitive token-based speech enhancement, highlighting direct parallel token prediction as a simple and efficient alternative. Audio demos\footnote{\url{https://jingyi49.github.io/demo/}} and source code\footnote{\url{https://github.com/jingyi49/dual-state}} are available online.

\end{abstract}


\IEEEpeerreviewmaketitle

\section{Introduction}
Speech enhancement (SE) aims to improve the quality and intelligibility of speech signals by suppressing noise, reverberation, and other distortions while preserving the underlying speech content~\cite{benesty2018fundamentals}. Most existing SE approaches operate on continuous acoustic representations, including time-frequency (T-F) features derived from the short-time Fourier transform (STFT)~\cite{zhao2024frcrnboostingfeaturerepresentation} and raw waveforms~\cite{defossez2019demucsdeepextractormusic,8707065}. Despite their architectural differences, both categories primarily formulate SE as a continuous signal estimation problem.

Recently, audio tokenization has emerged as a promising paradigm for speech processing by converting continuous audio signals into discrete representations~\cite{zeghidour2021soundstream,defossez2023encodec,kumar2023dac,mousavi2025discrete}. Such representations provide a compact latent space for modeling acoustic information~\cite{yang24h_interspeech}. Building upon this paradigm, neural audio codec (NAC)-based approaches have attracted increasing attention in SE. SELM~\cite{wang2024selmspeechenhancementusing} introduced semantic tokens into the SE pipeline. More recent methods, such as LLaSE-G1~\cite{kang2025llaseg1incentivizinggeneralizationcapability} and GenSE~\cite{yao2025gensegenerativespeechenhancement}, leverage language models to predict clean speech representations conditioned on noisy observations. By exploiting contextual dependencies through autoregressive modeling, these approaches have demonstrated competitive enhancement performance.

Despite their promising performance, autoregressive token-based approaches suffer from sequential generation, which can introduce substantial inference latency~\cite{sun2020emapproachnonautoregressiveconditional}. This limitation is particularly undesirable for latency-sensitive applications, such as telecommunications, hearing aids, and interactive speech systems. To address this issue, LL-SDR~\cite{li2026llsdrlowlatencyspeechenhancement} introduced a non-autoregressive framework that exploits discrete representations through a variance-ordered residual vector quantizer (VO-RVQ), encouraging the separation of speech and noise information within the latent space. However, LL-SDR does not directly frame enhancement as predicting clean acoustic token sequences from noisy speech representations; instead, it jointly trains a codec to separate speech and noise in the quantized latent space. Consequently, efficient non-autoregressive modeling of clean discrete acoustic tokens remains an important research direction. Previous work, such as Genhancer ~\cite{yang24h_interspeech}, has explored parallel acoustic token prediction, but its multi-codebook formulation still requires sequential generation across residual quantizers. In contrast, our framework directly predicts the entire clean token sequence in a single forward pass using a single-codebook neural codec, eliminating both temporal and inter-codebook generation dependencies. Unlike Kammoun et al.~\cite{kammoun2026modelingstrategiesspeechenhancement},
who investigate the enhancement of AR and NAR using codec-derived
representations, we follow the WavLM-based~\cite{Chen_2022} conditioning paradigm
adopted by recent AR-based approaches, such as LLaSE-G1
~\cite{kang2025llaseg1incentivizinggeneralizationcapability}
and UniSE~\cite{yan2026uniseunifiedframeworkdecoderonly},
and directly map continuous WavLM features to clean discrete
single-codebook FocalCodec~\cite{libera2025focalcodec} tokens in parallel. We adopt FocalCodec because it achieves high-quality speech reconstruction using a single codebook, enabling direct parallel token prediction without the additional inter-codebook dependencies introduced by multi-codebook codecs.

In this work, rather than proposing a more complex network architecture, we re-examine whether autoregressive generation is necessary for high-quality token-based speech enhancement. Our main contributions are summarized as follows:
\begin{itemize}

\item We formulate speech enhancement as direct non-autoregressive prediction of clean acoustic tokens from noisy speech representations, enabling parallel token generation with frozen pretrained encoders and decoders.

\item We provide empirical evidence that autoregressive generation is not necessary for competitive token-based speech enhancement, demonstrating comparable or superior perceptual quality to the evaluated AR baselines with substantially lower computational cost and inference latency.

\item We analyze the impact of predictor architecture, token rate, and discrete versus continuous representations, revealing important trade-offs among perceptual quality, linguistic consistency, and computational efficiency.

\end{itemize}
    

\section{Methods}

\begin{figure*}[t]
    \centering
    \includegraphics[width=1.0\textwidth]{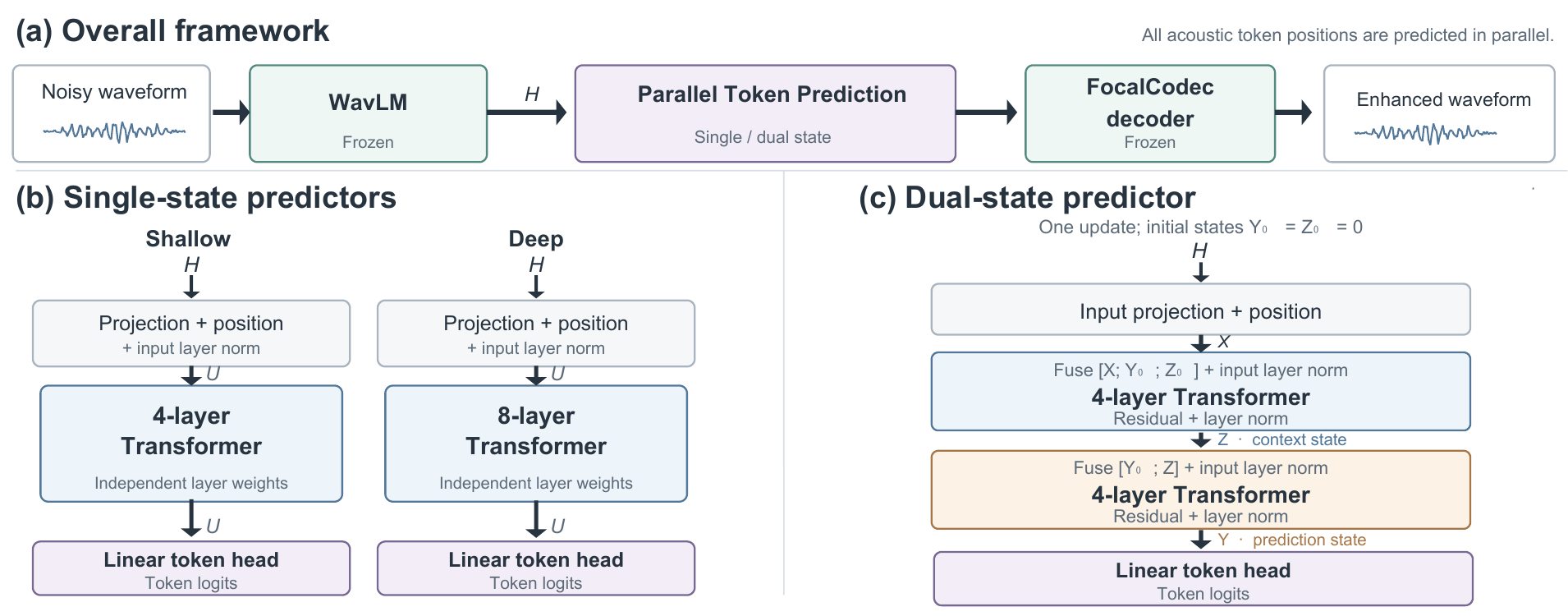}
    \caption{Overview of NAR speech enhancement framework:
    (a) overall pipeline; (b) shallow (4-layer) and deep (8-layer)
    single-state predictors; and (c) the dual-state predictor.}
    \label{fig:framework}
\end{figure*}

\subsection{Overall Framework}
We formulate speech enhancement as direct non-autoregressive prediction
of clean acoustic tokens from noisy speech representations. The overall
pipeline, shown in \cref{fig:framework}, consists of feature extraction, token prediction, and waveform
reconstruction.

Inspired by prior work on speech tokenization~\cite{kyutai2024moshi,mousavi2025discrete,ye2025codec,libera2025focalcodec,dellalibera2025focalcodecstream} and token-based speech enhancement, including LLaSE-G1~\cite{kang2025llaseg1incentivizinggeneralizationcapability} and UniSE~\cite{yan2026uniseunifiedframeworkdecoderonly}, we use a frozen WavLM encoder $E_{\mathrm{W}}$ to extract continuous representations from the noisy waveform $\mathbf{x} \in \mathbb{R}^{N}$:

\begin{equation}
    \mathbf{H} = \mathcal{A}\bigl(E_{\mathrm{W}}(\mathbf{x})\bigr)
    \in \mathbb{R}^{L \times D},
    \label{eq:feature_extraction}
\end{equation}
where $D$ denotes the feature dimension, $L$ is the number of target
token positions, and $\mathcal{A}$ aligns the feature sequence length
with the codec token sequence through linear interpolation.

A trainable predictor $f_{\theta}$ then maps $\mathbf{H}$ to token
logits. Applying a softmax over the vocabulary dimension yields
frame-wise token probabilities, from which the predicted tokens
are obtained:
\begin{equation}
    \begin{aligned}
        \mathbf{P}
        &= \operatorname{Softmax}\bigl(f_{\theta}(\mathbf{H})\bigr), \\
        \hat{c}_{\ell}
        &= \arg\max_{0 \leq k < K} P_{\ell,k},
        \qquad \ell = 1,\ldots,L,
    \end{aligned}
    \label{eq:token_prediction}
\end{equation}
where $\mathbf{P} \in \mathbb{R}^{L \times K}$ and $K$ is the
FocalCodec vocabulary size. The predictor includes the input
projection, contextual modeling network, and token classification
head. All token positions are predicted in parallel without
conditioning on previously generated tokens.

The estimated clean token sequence
$\hat{\mathbf{c}} = (\hat{c}_1,\ldots,\hat{c}_L)$ is subsequently
converted into an enhanced waveform using the frozen FocalCodec
decoder $D_{\mathrm{C}}$:
\begin{equation}
    \hat{\mathbf{s}} = D_{\mathrm{C}}(\hat{\mathbf{c}}).
    \label{eq:waveform_reconstruction}
\end{equation}

During training, the target sequence
$\mathbf{c}^{*} = Q_{\mathrm{C}}(\mathbf{s})$ is obtained from the
corresponding clean waveform $\mathbf{s}$ using the frozen FocalCodec
tokenizer $Q_{\mathrm{C}}$, which comprises the codec encoder and
quantization stage. Only the predictor parameters $\theta$ are
optimized, while WavLM and FocalCodec remain frozen. We train the predictor using cross-entropy loss between the predicted token distributions and the clean FocalCodec token sequences.

\subsection{Single-State Token Predictors}

We consider shallow and deep Transformer predictors that
differ in the number of encoder layers. The WavLM features
are first projected to dimension $d$, combined with learned
positional embeddings, and normalized:
\begin{equation}
    \begin{aligned}
        \mathbf{X}
        &=\operatorname{Linear}_{\mathrm{in}}(\mathbf{H})
        +\mathbf{E}_{\mathrm{pos}},\\
        \mathbf{U}^{(0)}
        &=\operatorname{LN}_{\mathrm{in}}(\mathbf{X}).
    \end{aligned}
    \label{eq:single_state_input}
\end{equation}
The representations are processed by $J$ independent,
non-causal Transformer encoder layers:
\begin{equation}
    \mathbf{U}^{(j)}
    =\mathcal{T}_{j}(\mathbf{U}^{(j-1)}),
    \quad j=1,\ldots,J,
    \label{eq:single_state_transformer}
\end{equation}
where each layer employs multi-head self-attention and
a GELU-based feed-forward network of dimension $4d$,
with pre-layer normalization and residual connections.
We use $J=4$ and $J=8$ for the shallow and deep
predictors, respectively. Token logits are obtained as
\begin{equation}
    f_{\theta}(\mathbf{H})
    =\operatorname{Linear}_{\mathrm{out}}
    (\mathbf{U}^{(J)}).
    \label{eq:single_state_output}
\end{equation}

\subsection{Dual-State Token Predictor}

We further investigate a dual-state predictor that
separates contextual modeling from token prediction.
Given $\mathbf{X}$ in \cref{eq:single_state_input},
it maintains a context state $\mathbf{Z}$ and a
prediction state $\mathbf{Y}$, initialized as
$\mathbf{Z}_0=\mathbf{Y}_0=\mathbf{0}$.

The context state is computed as
\begin{equation}
    \begin{aligned}
        \mathbf{U}_z
        &=F_z([\mathbf{X};\mathbf{Y}_0;\mathbf{Z}_0]),\\
        \mathbf{Z}
        &=\operatorname{LN}_z
        (\mathcal{T}_z(\mathbf{U}_z)+\mathbf{U}_z),
    \end{aligned}
    \label{eq:dual_context}
\end{equation}
followed by the prediction state:
\begin{equation}
    \begin{aligned}
        \mathbf{U}_y
        &=F_y([\mathbf{Y}_0;\mathbf{Z}]),\\
        \mathbf{Y}
        &=\operatorname{LN}_y
        (\mathcal{T}_y(\mathbf{U}_y)+\mathbf{U}_y),
    \end{aligned}
    \label{eq:dual_prediction}
\end{equation}
where $[\cdot;\cdot]$ denotes feature concatenation,
and $F_z$ and $F_y$ project $3d$ and $2d$ features
to dimension $d$, respectively. The independently
parameterized $\mathcal{T}_z$ and $\mathcal{T}_y$
are four-layer non-causal Transformer stacks.

Finally, token logits are obtained as
\begin{equation}
    f_{\theta}(\mathbf{H})
    =\operatorname{Linear}_{\mathrm{out}}(\mathbf{Y}).
    \label{eq:dual_output}
\end{equation}
Both state transformations are performed once,
enabling parallel token prediction without
autoregressive decoding.

\section{Experiments}

\begin{table*}[t]
\centering
\caption{DNSMOS (OVRL / SIG / BAK) under reverberant, non-reverberant, and real-recording conditions. Most values for the compared methods are taken from prior work~\cite{kang2025llaseg1incentivizinggeneralizationcapability} and ~\cite{li2024masksrmaskedlanguagemodel}. Values marked with * are obtained from our own evaluation.
\textbf{Best} and \underline{second-best} results are highlighted.}
\label{tab:mos_main}
\vspace{-5pt}

\setlength{\tabcolsep}{7pt}

\resizebox{1.0\linewidth}{!}{
\begin{tabular}{lcc ccc ccclll}
\toprule
\multirow{2}{*}{Model} & \multirow{2}{*}{Type} & \multirow{2}{*}{Discrete}
& \multicolumn{3}{c}{Reverb} & \multicolumn{3}{c}{No Reverb} & \multicolumn{3}{c}{Real}\\
\cmidrule(lr){4-6} \cmidrule(lr){7-9} \cmidrule(lr){10-12}
 & & & OVRL $\uparrow$ & SIG $\uparrow$ & BAK $\uparrow$  & OVRL $\uparrow$ & SIG $\uparrow$ & BAK $\uparrow$  & OVRL $\uparrow$ & SIG $\uparrow$ & BAK $\uparrow$\\
\midrule

Noisy        & --  & -- & 1.39 & 1.76 & 1.50  & 2.48 & 3.39 & 2.62  & 2.26
& 3.05
&2.51
\\

\midrule
Conv-TasNet ~\cite{8707065} & NAR & \xmark  & 2.01 & 2.42 & 2.71  & 3.00 & 3.09 & 3.34  & --& --&--\\
DEMUCS ~\cite{defossez2019demucsdeepextractormusic}     & NAR & \xmark  & 2.55 & 2.86 & 3.90  & 3.35 & 3.58 & 4.15  & 2.99& 3.26
&4.03
\\
FRCRN~\cite{zhao2024frcrnboostingfeaturerepresentation}        & NAR & \xmark  & 2.28 & 2.93 & 2.92  & 3.34 & 3.58 & 4.13  & 3.04
& 3.37
&3.98
\\
 VoiceFixer~\cite{Liu_2022}& NAR & \xmark& 3.13& 3.43&  4.02& 3.25& 3.50&4.11 & 3.08*& 3.37*&4.00*\\
\midrule

CDiffuSE~\cite{lu2022conditionaldiffusionprobabilisticmodel}  & Diffusion & \xmark&  2.19 &2.54 &2.30 & 3.05 &3.29 &3.64 & 2.78 &3.20 & 3.10
\\

SGMSE~\cite{Richter_2023} & Diffusion & \xmark  & 2.43 & 2.73 & 2.74 & 3.14 &3.50 & 3.71 & 2.79	&3.30 & 2.89 
\\

StoRM~\cite{Lemercier_2023} & Diffusion & \xmark  & 2.52 & 2.95 & 3.14 & 3.21	& 3.51 & 3.94 & 2.94 & 3.41 & 3.38 
\\
UniFlow MF~\cite{wang2025uniflowunifyingspeechfrontend} & Flow & \xmark  & 3.24 & 3.50 &4.02 & \underline{3.43}& 3.64 & \underline{4.22}  & --
& --
& --
\\

\midrule
SELM ~\cite{wang2024selmspeechenhancementusing}        & AR  & \cmark  & 2.70 & 3.16 & 3.58  & 3.26 & 3.51 & 4.10  & 3.12& 3.59&3.44
\\
MaskSR ~\cite{li2024masksrmaskedlanguagemodel}      & AR  & \cmark  & 3.25 & 3.53 & 4.07  & 3.34 & 3.59 & 4.12  & 3.14
& 3.43
&4.03
\\
AnyEnhance ~\cite{Zhang_2025}  & AR  & \cmark  & 3.20 & 3.50 & 4.04  & 3.42 & 3.64 & 4.18  & --& --&--\\
GenSE~\cite{yao2025gensegenerativespeechenhancement}        & AR  & \cmark  & 3.19 & 3.49 & 3.73  & \underline{3.43} & 3.65 & 4.18  & --& --&--\\
LLaSE-G1~\cite{kang2025llaseg1incentivizinggeneralizationcapability}     & AR  & \cmark  & 3.33 & 3.59 & 4.10  & 3.42 & 3.66 & 4.17  & 3.06*& 3.36*&3.96*\\
Omni-GSE ~\cite{mu2025continuousdiscretecrossdomaincollaborative} & AR &\cmark &3.31&3.63&4.17 & \textbf{3.44} & \textbf{3.71} & \textbf{4.25} & --& --&--\\
UniSE~\cite{yan2026uniseunifiedframeworkdecoderonly} & AR & \cmark & 3.41&\textbf{3.68} &4.12 &3.42 &\underline{3.67} &4.13 & 3.23*& 3.56* &3.96*\\
LL-SDR~\cite{li2026llsdrlowlatencyspeechenhancement}  & NAR & \cmark & 3.27 & 3.55 & 4.08  & 3.39 & 3.62 & 4.16  & 3.16 & 3.45 &4.05 \\
\midrule
\textbf{Dual-state (12.5Hz)}& NAR & \cmark &\textbf{3.46} &\underline{3.67}&\textbf{4.21}
&\textbf{3.44}&3.66&4.20&\textbf{3.44}&\textbf{3.67}&\textbf{4.19}\\
\textbf{Dual-state (25Hz)}& NAR & \cmark &\textbf{3.46} &\underline{3.67}&\textbf{4.21} &\textbf{3.44}&3.65&4.20&\underline{3.42}&\underline{3.65}&\underline{4.18}\\

\textbf{Dual-state (50Hz)} & NAR &
\cmark&\underline{3.43}&3.65&\underline{4.19}&3.42&3.65&4.19& 3.40& 3.64&4.17\\
\bottomrule
\end{tabular}
}
\vspace{-10pt}
\end{table*}

\subsection{Experimental Setup}
For the results reported in \cref{tab:mos_main}, we train our dual-state predictors using the DNS Challenge 2020 dataset~\cite{reddy2020interspeech}. We draw both noise signals and room impulse responses (RIRs) from the DNS dataset ~\cite{dubey2023icassp}. The training data consist of reverberant and non-reverberant speech samples in a 1:1 ratio, with audio segments randomly cropped to 10 seconds. We evaluate all models on the DNS Challenge 2020 test sets, covering both reverberant and non-reverberant conditions and real recordings. 

\subsection{Metrics}
Following prior token-based SE studies~\cite{
yao2025gensegenerativespeechenhancement,
kang2025llaseg1incentivizinggeneralizationcapability},
we evaluate enhanced speech in terms of perceptual quality,
speaker similarity, and linguistic consistency.
We use DNSMOS~\cite{reddy2021dnsmosnonintrusiveperceptualobjective}
to assess perceptual quality.
Speaker similarity is evaluated using embeddings extracted by
a WavLM-based speaker verification model%
\footnote{\url{https://huggingface.co/microsoft/wavlm-base-sv}}
to assess the preservation of speaker characteristics.
Additionally, we assess linguistic consistency using differential
word error rate (dWER). Both enhanced and clean speech are
transcribed using the same HuBERT-based CTC ASR model%
\footnote{\url{https://huggingface.co/facebook/hubert-large-ls960-ft}},
and dWER is computed using the clean-speech transcription as
the reference. Lower dWER indicates greater transcription consistency.

\subsection{Baselines}
We compare our method with three categories of speech enhancement (SE) baselines.
First, we consider conventional SE methods, including
Conv-TasNet~\cite{8707065},
Demucs~\cite{defossez2019demucsdeepextractormusic},
FRCRN~\cite{zhao2024frcrnboostingfeaturerepresentation},
and VoiceFixer~\cite{Liu_2022}.
Second, we include diffusion- and flow-based generative methods,
such as CDiffuSE~\cite{lu2022conditionaldiffusionprobabilisticmodel},
SGMSE~\cite{Richter_2023},
StoRM~\cite{Lemercier_2023},
and UniFlow~\cite{wang2025uniflowunifyingspeechfrontend}.
Finally, we compare against discrete token-based SE systems,
including SELM~\cite{wang2024selmspeechenhancementusing},
MaskSR~\cite{li2024masksrmaskedlanguagemodel},
AnyEnhance~\cite{Zhang_2025},
GenSE~\cite{yao2025gensegenerativespeechenhancement},
LLaSE-G1~\cite{kang2025llaseg1incentivizinggeneralizationcapability},
Omni-GSE~\cite{mu2025continuousdiscretecrossdomaincollaborative},
and UniSE~\cite{yan2026uniseunifiedframeworkdecoderonly}.

\subsection{Results}
As shown in \cref{tab:mos_main}, the 12.5-Hz and 25-Hz dual-state predictors achieve the highest reverberant OVRL of 3.46 and match the best non-reverberant score of 3.44. In real recordings, the 12.5-Hz variant leads all three DNSMOS components, achieving an OVRL of 3.44 and exceeding UniSE by 0.21. Both lower-rate variants outperform the 50-Hz variant in OVRL across all conditions, suggesting that higher token rates are not necessary for better DNSMOS performance. These results support direct parallel token prediction as an effective alternative to AR generation for
perceptually oriented SE.


\paragraph{Continuous vs. Discrete Prediction}
To evaluate discrete acoustic token prediction, we compare it with continuous latent prediction using three VAE-based configurations and a WavLM feature prediction baseline using the same predictor architecture. As shown in \cref{tab:representation_ablation}, the token predictor achieves the highest scores across all three DNSMOS components under both reverberant and non-reverberant conditions. Compared with the strongest VAE baseline, \texttt{ear\_vae2}, token prediction improves OVRL from 2.37 to 3.43 under reverberation and from 2.42 to 3.42 without reverberation, yielding gains of 1.06 and 1.00, respectively. SIG increases by 1.02 and 0.96, while BAK improves by 0.39 and 0.45. Compared with continuous WavLM feature prediction followed by vocoder synthesis ~\cite{mousavi2024extractdiscreteaudiotokens}, discrete token prediction consistent gains across OVRL, SIG, and BAK under both conditions. We find this result particularly interesting, as discrete audio tokens typically discard relevant information and have historically underperformed continuous representations across several tasks~\cite{mousavi2026dasb}. Our findings, instead, show that modern audio tokenization, combined with effective speech enhancement architectures, can outperform conventional systems based on continuous representations.

\begin{table}[t]
    \centering
    \begin{threeparttable}
        \caption{DNSMOS comparison of continuous latent prediction
        and discrete token prediction. }
        \label{tab:representation_ablation}

        \footnotesize
        \setlength{\tabcolsep}{2.5pt}
        \renewcommand{\arraystretch}{1.12}

        \begin{tabular*}{\columnwidth}
        {@{\extracolsep{\fill}}l ccc ccc@{}}
            \toprule
            \multirow{2}{*}{Method}
            & \multicolumn{3}{c}{Reverb}
            & \multicolumn{3}{c}{No Reverb} \\
            \cmidrule(lr){2-4}
            \cmidrule(lr){5-7}
            & OVRL $\uparrow$ & SIG $\uparrow$ & BAK $\uparrow$
            & OVRL $\uparrow$ & SIG $\uparrow$ & BAK $\uparrow$ \\
            \midrule

            VAE (\texttt{ear\_vae2})\tnote{a}
            & 2.37 & 2.63 & 3.80
            & 2.42 & 2.69 & 3.74 \\

            VAE (\texttt{kvae})\tnote{b}
            & 1.80 & 2.13 & 3.33
            & 1.88 & 2.21 & 3.38 \\

            VAE (\texttt{same\_s})\tnote{c}
            & 1.66 & 1.98 & 3.19
            & 1.51 & 1.74 & 3.23 \\

            \midrule

            WavLM prediction
            & 3.36& 3.62 & 4.14 
            &3.39& 3.63 & 4.17\\

            \midrule
            \makecell[l]{Token prediction\\(dual-state, 50\,Hz)}
            & \textbf{3.43} & \textbf{3.65} & \textbf{4.19}
            & \textbf{3.42} & \textbf{3.65} & \textbf{4.19} \\

            \bottomrule
        \end{tabular*}

        \begin{tablenotes}[flushleft]
            \scriptsize
            \item[a] \url{https://huggingface.co/earlab/EAR_VAE2}
            \item[b] \url{https://huggingface.co/kandinskylab/KVAE-Audio}
            \item[c] \url{https://huggingface.co/stabilityai/SAME-S}
        \end{tablenotes}
    \end{threeparttable}
\end{table}

\paragraph{Predictor Architecture}
As shown in \cref{tab:predictor_ablation}, all three predictors achieve nearly identical DNSMOS scores, whereas dWER differs substantially. The dual-state predictor achieves a dWER of 0.12, compared with 0.44 and 0.16 for the shallow and deep single-state predictors, respectively. This represents a 25\% relative reduction over the deep baseline while matching its speaker similarity of 0.97. These results highlight improved linguistic consistency with the dual-state predictor despite comparable DNSMOS performance.

\paragraph{Computational Cost}
As shown in \cref{tab:complexity_fidelity}, all three dual-state variants require fewer inference parameters and MACs and achieve lower CPU and GPU RTFs than the evaluated baselines. The real-time factor (RTF) is defined as the inference time divided by the input audio duration. Relative to LLaSE-G1, the 12.5-Hz variant reduces parameters and MACs by 89.4\% and 87.8\%, respectively, with CPU and GPU speedups of $4.80\times$ and $4.57\times$. These results highlight the computational efficiency of direct NAR token prediction.

\paragraph{Speaker Similarity and Linguistic Consistency}
As shown in \cref{tab:complexity_fidelity}, the 50-Hz dual-state predictor achieves higher speaker similarity (0.97 vs.\ 0.96) and lower dWER (0.12 vs.\ 0.14) than LLaSE-G1, although QuarkAudio-UniSE performs best on both metrics. Reducing the token rate to 12.5~Hz decreases speaker similarity to 0.95 and increases dWER to 0.20. Together with the DNSMOS results, these findings highlight a trade-off: lower-rate variants achieve higher perceptual quality scores, whereas higher-rate variants better preserve speaker characteristics and linguistic consistency.

\begin{table}[t]
    \centering
    \caption{Predictor ablation: shallow/deep single-state and
    dual-state models. SS denotes speaker similarity.}
    \label{tab:predictor_ablation}

    \footnotesize
    \setlength{\tabcolsep}{2.5pt}
    \renewcommand{\arraystretch}{1.1}

    \resizebox{0.5\textwidth}{!}{%
    \begin{tabular}{@{}l ccc ccc @{\hspace{6pt}}cc@{}}
        \toprule
        \multirow{2}{*}{Predictor}
        & \multicolumn{3}{c}{Reverb}
        & \multicolumn{3}{c}{No Reverb}
        & \multirow{2}{*}{dWER $\downarrow$}
        & \multirow{2}{*}{SS $\uparrow$} \\
        \cmidrule(lr){2-4}\cmidrule(lr){5-7}
        & OVRL $\uparrow$ & SIG $\uparrow$ & BAK $\uparrow$
        & OVRL $\uparrow$ & SIG $\uparrow$ & BAK $\uparrow$
        & & \\
        \midrule
        Shallow
        & \textbf{3.43} & \textbf{3.65} & \textbf{4.19}
        & \textbf{3.43} & 3.64 & \textbf{4.20}
        & 0.44 & 0.93 \\

        Deep
        & \textbf{3.43} & \textbf{3.65} & \textbf{4.19}
        & 3.42 & 3.64 & 4.19
        & 0.16 & \textbf{0.97} \\

        \textbf{Dual-state}
        & \textbf{3.43} & \textbf{3.65} & \textbf{4.19}
        & 3.42 & \textbf{3.65} & 4.19
        & \textbf{0.12} & \textbf{0.97} \\
        \bottomrule
    \end{tabular}
    }
\end{table}

\begin{table}[t]
    \centering
    \caption{Computational cost, speaker similarity (SS), and dWER.
    Computational cost is measured using the same 10-s waveform.
    Parameters include all inference modules.}
    \label{tab:complexity_fidelity}

    \setlength{\tabcolsep}{3pt}
    \renewcommand{\arraystretch}{1.12}

    \resizebox{\columnwidth}{!}{%
    \begin{tabular}{l r r r r r r}
        \toprule
        \multirow{2}{*}{Model}
        & \multicolumn{4}{c}{Computational Cost}
        & \multicolumn{2}{c}{Fidelity} \\
        \cmidrule(lr){2-5}
        \cmidrule(lr){6-7}

        & \makecell{Params.\\(M)} $\downarrow$
        & \makecell{GMACs\\(10\,s)} $\downarrow$
        & \makecell{RTF\\CPU} $\downarrow$
        & \makecell{RTF\\GPU} $\downarrow$
        & \makecell{SS $\uparrow$}
        & \makecell{dWER $\downarrow$} \\

        \midrule

        LLaSE-G1
        & 1283.05 & 688.04 & 0.326 & 0.009
        & 0.96 & 0.14 \\

        QuarkAudio-UniSE
        & 253.98 & 427.80 & 0.640 & 0.172
        & \textbf{0.98} & \textbf{0.10} \\

        \midrule

        Dual-state (50\,Hz)
        & \textbf{135.02} & 92.75
        & 0.073 & \textbf{0.002}
        & 0.97 & 0.12 \\

        Dual-state (25\,Hz)
        & 136.07 & 85.48
        & \textbf{0.048} & \textbf{0.002}
        & 0.96 & 0.13 \\

        Dual-state (12.5\,Hz)
        & 136.59 & \textbf{83.66}
        & 0.068 & \textbf{0.002}
        & 0.95 & 0.20 \\

        \bottomrule
    \end{tabular}%
    }

    \vspace{3pt}
    \begin{minipage}{\columnwidth}
        \scriptsize
        CPU: AMD EPYC 9655 with 4 threads.
        GPU: NVIDIA H100 MIG \texttt{3g.40gb}.
        RTF is measured in FP32 over the complete inference
        pipeline, excluding model loading and file I/O.
        Results are medians of five runs after two warm-up runs.
        MACs include matrix multiplication, convolution, and
        attention operations, but exclude FFT and element-wise
        operations.
    \end{minipage}
\end{table}

\section{Conclusion}
We investigated whether autoregressive
generation is necessary for token-based speech enhancement
by formulating enhancement as direct parallel prediction
of clean acoustic tokens. Our experiments show that this NAR approach achieves
competitive or superior perceptual quality compared
to the evaluated AR methods, while substantially
reducing computational cost and inference latency.
Further analyses show that the dual-state predictor
improves linguistic consistency over single-state
alternatives, while token rate introduces a trade-off
between perceptual quality and content preservation.
Discrete token prediction also outperforms the evaluated
continuous latent baselines. Taken together, these findings suggest that
autoregressive generation is not a prerequisite for
competitive token-based speech enhancement.


\begingroup
\sloppy
\bibliographystyle{IEEEtran}
\bibliography{references}
\endgroup

\vspace{12pt}

\end{document}